\documentclass{article}
\usepackage{spconf,amsmath,graphicx,hyperref}
\usepackage{multirow}
\usepackage{xcolor}
\usepackage{textcomp}
\usepackage{amssymb,amsfonts}
\usepackage{algorithmic}

\usepackage[caption=false,font=footnotesize]{subfig}
\usepackage{caption}
\title{ENTROPY-REGULARIZED STATIC-DYNAMIC ROUTING OF MULTI-ATLAS RIEMANNIAN CONNECTOMES FOR MULTISITE RS-FMRI CLASSIFICATION}
\name{Fuad Noman$^{1,*}$, Raphaël C.-W. Phan$^{1}$, Hernando Ombao$^{2}$,Chee-Ming Ting$^{1}$ \thanks{\mbox{\textsuperscript{*}Corresponding author: Fuad Noman, Fuad.Noman@monash.edu}}}
\address{
$^{1}$School of Information Technology, Monash University Malaysia, Selangor, Malaysia\\
$^{2}$Statistics Program, King Abdullah University of Science and Technology, Thuwal, Saudi Arabia
}

\begin{document}
%
\maketitle
\begin{abstract}
Static functional connectivity (FC) provides stable whole-scan representations, whereas dynamic FC captures transient network reconfiguration but is more sensitive to temporal scale and estimation variability. Yet current static--dynamic and multi-atlas approaches address these dimensions separately: they do not explicitly learn a subject- and atlas-specific branch preference between whole-scan and multiscale dynamic Riemannian representations. We propose RESDAR, a Riemannian Entropy-Regularized Static--Dynamic Adaptive Routing framework that maps shrinkage covariance states to fold-specific Log-Euclidean coordinates, initializes the dynamic encoder by masked multiscale self-supervision, and learns entropy-regularized routing before adaptive multi-atlas fusion. This formulation permits dynamic evidence to be used selectively across heterogeneous subjects and parcellations. Under five-fold site- and diagnosis-stratified evaluation, RESDAR achieves 72.08\% accuracy and 77.44\% AUC on ABIDE, and 69.52\% accuracy and 75.35\% AUC on REST-meta-MDD. Ablations support complementary contributions from pretraining, adaptive routing, and entropy regularization, while held-out analyses reveal cohort-dependent routing patterns and FDR-supported regional evidence.
\end{abstract}
\begin{keywords}
resting-state fMRI, functional connectivity, Riemannian representation, adaptive routing, brain disorder classification
\end{keywords}

\section{Introduction}

Resting-state fMRI classification commonly summarizes each
atlas-derived BOLD sequence by a whole-scan functional-connectivity
(FC) matrix. Shrinkage covariance provides stable SPD connectomes, and
tangent-space linear models remain strong baselines
\cite{dadi2019benchmark}; however, whole-scan averaging suppresses
transient network reconfiguration. Windowed FC captures time-varying
structure but is more sensitive to temporal scale, sampling variability,
motion, and non-neural fluctuations \cite{lurie2020questions,
vidaurre2024controversy}, while static and dynamic connectomes often
encode overlapping information \cite{matkovic2023similar}. Thus, the
key question is when dynamic FC provides reliable information beyond
the static connectome.

Recent work addresses different aspects of this problem. Temporal models extract local-to-global, time--frequency, or decomposed signal representations beyond a single FC matrix \cite{bedel2023bolt,jeong2024brainwavenet,yu2026deci}, while self-supervised learning (SSL) exploits unlabeled fMRI structure through masked prediction and contrastive objectives \cite{ortegacaro2024brainlm,li2026twotst}. Static--dynamic integration has been pursued through cross-attention
and adaptive weighting \cite{ma2024mgca,kang2026raff}, while multi-atlas
methods exploit complementary parcellations through graph fusion,
consistency learning, Transformer pretraining, deep ensembles, and
cross-atlas contrastive alignment
\cite{chen2026mafgnn,xu2025aidfusion,lee2024spectral,
mahler2023metaformer,liu2024made,zhang2024multiatlas}. Our previous studies similarly explored joint static--dynamic augmentation, shrinkage-based graph autoencoding, and subject-adaptive multi-graph learning \cite{tan2023unified,noman2024gae,noman2026adaptive}. Collectively, these advances demonstrate the value of temporal modeling, self-supervision, adaptive fusion, and atlas diversity, but they leave unresolved how static and dynamic evidence should be selected jointly at the subject and atlas levels. In particular, existing static--dynamic models do not formulate an explicit atlas-specific branch decision over multiscale Riemannian covariance states, while multi-atlas schemes fuse parcellation views without explicitly determining whether whole-scan or dynamic evidence is more reliable within each atlas. Such flexibility is particularly relevant across heterogeneous cohorts and brain disorders, for which the incremental value of dynamic FC is unlikely to be uniform. Moreover, cohort construction and validation design can materially affect apparent model rankings \cite{dong2025framework}.

We therefore propose \textbf{RESDAR}, a \emph{Riemannian
Entropy-Regularized Static--Dynamic Adaptive Routing} framework.
Its contributions are: (1) fold-contained Log-Euclidean modeling of
whole-scan and multiscale dynamic covariances with masked multiscale
pretraining; (2) entropy-regularized subject--atlas routing that learns
the static--dynamic contribution rather than imposing a fixed mixture;
and (3) hierarchical fusion that first routes within each atlas and
then adaptively combines the routed atlas representations.

\begin{figure*}[!ht]
    \centering
    \includegraphics[width=\textwidth]{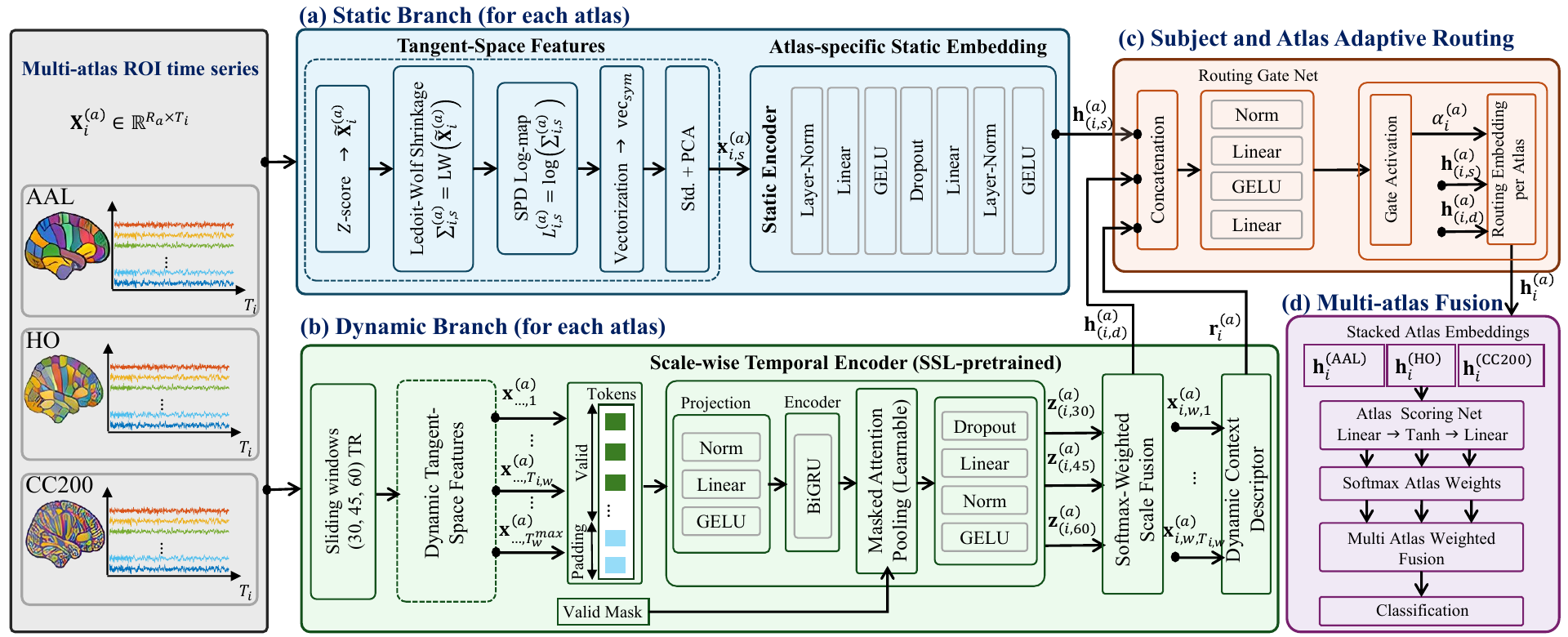}
    \caption{RESDAR overview. Static whole-scan and multiscale dynamic
    Log-Euclidean representations are routed by a subject- and atlas-specific
    gate using dynamic context, followed by adaptive atlas fusion.
    Fold-wise SSL pretraining is omitted; all data-dependent transforms are
    fitted on training subjects only.}
    \label{fig:resdar}
    \vspace{-0.1in}
\end{figure*}

\section{Methodology}


\noindent\textbf{Problem formulation.}
Let $\widetilde{\mathbf X}^{(a)}_i\in\mathbb{R}^{R_a\times T_i}$, $i=1,\ldots,N$, denote the temporally standardized ROI time series of subject $i$
under atlas $a\in\mathcal{A}=\{\mathrm{AAL},\mathrm{HO},\mathrm{CC200}\}$,
where $R_a$ and $T_i$ denote the numbers of ROIs and retained time
points, respectively, and $y_i\in\{0,1\}$ is the diagnostic label.
We seek a subject-level classifier whose static--dynamic contribution
can vary across subjects and atlases.


\noindent\textbf{Overall framework.}
As illustrated in Fig.~\ref{fig:resdar}, RESDAR derives whole-scan
static and multiscale windowed covariances for each subject--atlas pair
and maps them to fold-specific Log-Euclidean coordinates. Static and
dynamic embeddings are then combined by a subject- and atlas-specific
gate informed by dynamic context, followed by adaptive fusion across
atlases. The dynamic encoder is initialized by masked multiscale
self-supervision.

\vspace{-0.1in}
\subsection{Static and Dynamic Riemannian Representations}
\vspace{-0.05in}

For each subject--atlas pair, the static branch estimates a whole-scan
Ledoit--Wolf covariance, whereas the dynamic branch partitions
$\widetilde{\mathbf X}^{(a)}_i$ into overlapping windows
$w\in\mathcal W=\{30,45,60\}$ TR with stride approximately $w/2$,
retaining the terminal valid window when required:
{
\setlength{\abovedisplayskip}{4pt}
\setlength{\belowdisplayskip}{4pt}
\begin{equation}
\boldsymbol{\Sigma}^{(a)}_{i,s}
=\operatorname{LW}\!\left(\widetilde{\mathbf X}^{(a)}_i\right),
\quad
\boldsymbol{\Sigma}^{(a)}_{i,w,t}
=\operatorname{LW}\!\left(\widetilde{\mathbf X}^{(a)}_{i,w,t}\right).
\label{eq:covariance}
\end{equation}
}
After eigenvalue flooring, the SPD covariances are mapped by
$\mathbf L=\log(\boldsymbol{\Sigma})$. Within each outer fold, the
static reference $\overline{\mathbf L}^{(a)}_s$ is the mean
log-covariance of the training subjects; the dynamic reference
$\overline{\mathbf L}^{(a)}_d$ is obtained by averaging dynamic
log-covariances within each scale and then equally across scales and
training subjects. Centered log-matrices are mapped to Euclidean features by symmetric
vectorization, training-fold standardization, and PCA:
{
\setlength{\abovedisplayskip}{4pt}
\setlength{\belowdisplayskip}{4pt}
\begin{equation}
\begin{aligned}
\mathbf x^{(a)}_{i,s}
&=P^{(a)}_sS^{(a)}_s
\!\left[
\operatorname{vec}_{\rm sym}
\!\left(\mathbf L^{(a)}_{i,s}-\overline{\mathbf L}^{(a)}_s\right)
\right],\\
\mathbf x^{(a)}_{i,w,t}
&=P^{(a)}_dS^{(a)}_d
\!\left[
\operatorname{vec}_{\rm sym}
\!\left(\mathbf L^{(a)}_{i,w,t}-\overline{\mathbf L}^{(a)}_d\right)
\right].
\end{aligned}
\label{eq:logeuclidean}
\end{equation}
}
Here, $\operatorname{vec}_{\rm sym}(\cdot)$ denotes symmetric
half-vectorization with $\sqrt{2}$ scaling of off-diagonal entries.
For each atlas, all dynamic scales share the same reference, scaler,
and PCA transformation, while the static branch uses a separate
training-fold transformation. Finally, $\mathbf x^{(a)}_{i,s}$ is
encoded as $\mathbf h^{(a)}_{i,s}\in\mathbb R^{32}$, whereas
$\{\mathbf x^{(a)}_{i,w,t}\}_{t=1}^{T_{i,w}}$ forms the variable-length
sequence processed by the dynamic encoder.

\begin{table*}[!ht]
    \centering
    \caption{Classification performance (mean$\pm$SD over five test folds);
    best per dataset/metric in bold.}
    \label{tab:main_results}

    \resizebox{\textwidth}{!}{
    \setlength{\tabcolsep}{2.6pt}

    \begin{tabular}{lcccc|cccc}
    \hline
    & \multicolumn{4}{c}{ABIDE}
    & \multicolumn{4}{c}{REST-meta-MDD} \\
    \cline{2-5}\cline{6-9}
    Method
    & ACC & SEN & SPE & AUC
    & ACC & SEN & SPE & AUC \\
    \hline

    Static FC + Elastic-Net
    & $69.95_{\pm4.27}$
    & $70.81_{\pm6.72}$
    & $69.09_{\pm3.24}$
    & $75.86_{\pm3.15}$
    & $66.33_{\pm1.60}$
    & $69.16_{\pm1.08}$
    & $63.29_{\pm3.91}$
    & $71.64_{\pm0.67}$ \\

    Dynamic FC + Elastic-Net
    & $71.59_{\pm2.68}$
    & $70.34_{\pm4.29}$
    & $72.89_{\pm6.58}$
    & $\mathbf{78.35_{\pm1.14}}$
    & $65.33_{\pm1.41}$
    & $65.06_{\pm2.41}$
    & $65.62_{\pm3.28}$
    & $70.88_{\pm1.65}$ \\

    \hline

    MAF-GNN~\cite{chen2026mafgnn}
    & $62.71_{\pm5.93}$
    & $68.03_{\pm31.76}$
    & $57.72_{\pm28.01}$
    & $70.65_{\pm4.39}$
    & $58.90_{\pm3.70}$
    & $56.02_{\pm6.38}$
    & $61.99_{\pm8.25}$
    & $60.14_{\pm3.82}$ \\

    AIDFusion~\cite{xu2025aidfusion}
    & $63.77_{\pm3.86}$
    & $57.78_{\pm10.96}$
    & $69.36_{\pm6.80}$
    & $70.25_{\pm4.38}$
    & $58.28_{\pm2.26}$
    & $54.94_{\pm10.57}$
    & $61.88_{\pm8.28}$
    & $62.73_{\pm2.91}$ \\

    Spectral Multi-Atlas GNN~\cite{lee2024spectral}
    & $67.05_{\pm2.40}$
    & $\mathbf{71.29_{\pm8.73}}$
    & $63.03_{\pm11.98}$
    & $74.97_{\pm0.98}$
    & $66.33_{\pm2.24}$
    & $69.28_{\pm3.38}$
    & $63.17_{\pm2.40}$
    & $71.93_{\pm2.49}$ \\

    METAFormer~\cite{mahler2023metaformer}
    & $67.25_{\pm4.50}$
    & $70.05_{\pm15.64}$
    & $64.42_{\pm21.66}$
    & $74.86_{\pm3.06}$
    & $61.96_{\pm0.71}$
    & $67.47_{\pm13.25}$
    & $56.01_{\pm14.52}$
    & $69.70_{\pm2.40}$ \\

    MADE-for-ASD~\cite{liu2024made}
    & $67.63_{\pm2.29}$
    & $67.79_{\pm13.03}$
    & $67.60_{\pm8.87}$
    & $76.19_{\pm1.30}$
    & $64.58_{\pm0.66}$
    & $67.47_{\pm6.93}$
    & $61.49_{\pm6.26}$
    & $70.28_{\pm1.84}$ \\

    \hline

    \textbf{RESDAR (Ours)}
    & $\mathbf{72.08_{\pm1.05}}$
    & $70.50_{\pm3.02}$
    & $\mathbf{73.58_{\pm2.34}}$
    & $77.44_{\pm1.32}$
    & $\mathbf{69.52_{\pm1.25}}$
    & $\mathbf{72.17_{\pm1.50}}$
    & $\mathbf{66.66_{\pm2.81}}$
    & $\mathbf{75.35_{\pm1.60}}$ \\

    \hline
    \end{tabular}}
\end{table*}

\begin{table*}[!ht]
    \centering
    \caption{RESDAR ablation results (mean$\pm$SD over five test folds);
    best per dataset/metric in bold.}
    \label{tab:ablation}

    \resizebox{\textwidth}{!}{
    \setlength{\tabcolsep}{2.8pt}

    \begin{tabular}{lcccc|cccc}
    \hline
    & \multicolumn{4}{c|}{ABIDE}
    & \multicolumn{4}{c}{REST-meta-MDD} \\
    \cline{2-5}\cline{6-9}
    Configuration
    & ACC & SEN & SPE & AUC
    & ACC & SEN & SPE & AUC \\
    \hline

    w/o Dynamic Connectivity
    & $68.89_{\pm2.61}$
    & $67.59_{\pm6.12}$
    & $70.20_{\pm1.95}$
    & $75.83_{\pm1.84}$
    & $67.90_{\pm1.16}$
    & $69.88_{\pm2.29}$
    & $65.76_{\pm2.56}$
    & $74.36_{\pm1.95}$ \\

    w/o Entropy Regularization
    & $68.99_{\pm2.03}$
    & $68.37_{\pm5.43}$
    & $69.64_{\pm1.71}$
    & $76.30_{\pm1.30}$
    & $67.90_{\pm1.66}$
    & $69.88_{\pm2.33}$
    & $65.76_{\pm4.74}$
    & $75.19_{\pm1.19}$ \\

    w/o Masked-Scale Pretraining
    & $70.72_{\pm2.15}$
    & $66.39_{\pm4.63}$
    & $\mathbf{74.91_{\pm1.58}}$
    & $76.61_{\pm2.38}$
    & $68.52_{\pm1.86}$
    & $69.40_{\pm0.99}$
    & $67.58_{\pm3.88}$
    & $74.15_{\pm1.71}$ \\

    w/o Adaptive Routing
    & $70.34_{\pm2.48}$
    & $67.77_{\pm6.51}$
    & $72.84_{\pm2.65}$
    & $76.47_{\pm2.77}$
    & $\mathbf{69.52_{\pm0.99}}$
    & $70.72_{\pm3.87}$
    & $\mathbf{68.22_{\pm3.52}}$
    & $74.87_{\pm1.29}$ \\

    \textbf{Full RESDAR}
    & $\mathbf{72.08_{\pm1.05}}$
    & $\mathbf{70.50_{\pm3.02}}$
    & $73.58_{\pm2.34}$
    & $\mathbf{77.44_{\pm1.32}}$
    & $\mathbf{69.52_{\pm1.25}}$
    & $\mathbf{72.17_{\pm1.50}}$
    & $66.66_{\pm2.81}$
    & $\mathbf{75.35_{\pm1.60}}$ \\

    \hline
    \end{tabular}}
    \vspace{-0.1in}
\end{table*}

\subsection{Multiscale Dynamic Encoding and Pretraining}
\vspace{-0.05in}

For each atlas and scale $w\in\mathcal W$, the projected dynamic states
form a variable-length sequence
$\mathbf X^{(a)}_{i,w}
=[\mathbf x^{(a)}_{i,w,1},\ldots,
\mathbf x^{(a)}_{i,w,T_{i,w}}]^\top$.
As shown in Fig.~\ref{fig:resdar}, the temporal encoder produces a
scale-specific embedding $\mathbf z^{(a)}_{i,w}\in\mathbb R^{32}$.
Sequences are padded for batching; the valid mask excludes padding
from attention. A learned scorer shared across scales within each atlas produces
$s^{(a)}_{i,w}$, yielding
{
\setlength{\abovedisplayskip}{4pt}
\setlength{\belowdisplayskip}{4pt}
\begin{equation}
\omega^{(a)}_{i,w}
=
\frac{\exp(s^{(a)}_{i,w})}
{\sum_{w'\in\mathcal W}\exp(s^{(a)}_{i,w'})},
\quad
\mathbf h^{(a)}_{i,d}
=
\sum_{w\in\mathcal W}
\omega^{(a)}_{i,w}\mathbf z^{(a)}_{i,w}.
\label{eq:dynamic_encoding}
\end{equation}
}
The unpadded projected sequences yield a dynamic-context descriptor $\mathbf r^{(a)}_i\in\mathbb R^4$ summarizing temporal support, mean within-scale dispersion, cross-scale dispersion variability, and disagreement among scale-wise token means. It is training-fold standardized and used only for routing.

For fold-wise SSL pretraining on training subjects, feature-channel masks shared across time and whole-token masks corrupt valid states, which are zeroed. An auxiliary linear head reconstructs masked tokens from BiGRU features using Smooth-$L_1$
loss, while cross-scale consistency aligns same-subject embeddings across scales. Let $M_{\rm SSL}$ denote the masked valid entries and $\mathcal P$ the three scale pairs: 
{
\setlength{\abovedisplayskip}{4pt}
\setlength{\belowdisplayskip}{3pt}
\begin{equation}
\mathcal L_{\rm mask}
=
\operatorname{SmoothL1}\!\left(
\widehat{\mathbf X}^{(a)}_{i,w}[M_{\rm SSL}],
\mathbf X^{(a)}_{i,w}[M_{\rm SSL}]
\right),
\label{eq:mask_loss}
\end{equation}
\begin{equation}
\mathcal L_{\rm sc}
=
\frac{1}{|\mathcal P|}
\sum_{(w,w')\in\mathcal P}
\left[
1-
\frac{
\mathbf z_{i,w}^{(a)\top}\mathbf z_{i,w'}^{(a)}
}{
\|\mathbf z_{i,w}^{(a)}\|_2
\|\mathbf z_{i,w'}^{(a)}\|_2
}
\right].
\label{eq:scale_loss}
\end{equation}
}
$\widehat{\mathbf X}^{(a)}_{i,w}$ is the reconstructed sequence, and the objective is
$\mathcal L_{\rm SSL}
=\lambda_{\rm mask}\mathcal L_{\rm mask}
+\lambda_{\rm sc}\mathcal L_{\rm sc}$.
After pretraining, reconstruction heads are discarded and temporal encoders initialize the supervised dynamic branch.

\subsection{Entropy-Regularized Routing and Atlas Fusion}
\vspace{-0.05in}

For each subject--atlas pair, RESDAR concatenates the static and dynamic embeddings with the dynamic-context descriptor,
$\mathbf c_i^{(a)}
=[\mathbf h_{i,s}^{(a)};\mathbf h_{i,d}^{(a)};
\mathbf r_i^{(a)}]\in\mathbb R^{68}$.
An atlas-specific gate $g_a(\cdot)$ predicts the routing coefficient:
{
\setlength{\abovedisplayskip}{4pt}
\setlength{\belowdisplayskip}{4pt}
\begin{equation}
    \alpha_i^{(a)}
    =\sigma\!\left(g_a(\mathbf c_i^{(a)})\right),\quad
    \mathbf h_i^{(a)}
    =(1-\alpha_i^{(a)})\mathbf h_{i,s}^{(a)}
    +\alpha_i^{(a)}\mathbf h_{i,d}^{(a)}.
    \label{eq:routing}
\end{equation}
}
Here, $\alpha_i^{(a)}\in[0,1]$; values near zero and one favor static and dynamic evidence, respectively. Ambiguity around $\alpha=0.5$ is discouraged using binary entropy:
{
\setlength{\abovedisplayskip}{4pt}
\setlength{\belowdisplayskip}{4pt}
\begin{equation}
    \begin{aligned}
    \mathcal L_{\rm ent}
    &=\frac{1}{N|\mathcal A|}
      \sum_{i=1}^{N}\sum_{a\in\mathcal A}
      H\!\left(\alpha_i^{(a)}\right),\\
    H(\alpha)
    &=-\frac{\alpha\log\alpha+(1-\alpha)\log(1-\alpha)}
            {\log 2}.
    \end{aligned}
    \label{eq:routing_loss}
\end{equation}
}
The supervised objective is
$\mathcal L=\mathcal L_{\rm CE}+\eta(e)\lambda_H\mathcal L_{\rm ent}$,
where $\mathcal L_{\rm CE}$ is classification cross-entropy and $\eta(e)$ schedules the penalty; minimizing entropy promotes
decisive routing without favoring either branch. The routed atlas representations are adaptively fused. A scorer shared across atlases produces
$u_i^{(a)}=s_{\rm atl}(\mathbf h_i^{(a)})$, with
{
\setlength{\abovedisplayskip}{4pt}
\setlength{\belowdisplayskip}{4pt}
\begin{equation}
    \beta_i^{(a)}
    =\frac{\exp(u_i^{(a)})}
    {\sum_{a'\in\mathcal A}\exp(u_i^{(a')})},
    \quad
    \mathbf h_i^{\rm fused}
    =\sum_{a\in\mathcal A}\beta_i^{(a)}\mathbf h_i^{(a)}.
    \label{eq:atlas_fusion}
\end{equation}
}
The fused representation is passed to an MLP classifier.

\begin{figure*}[!t]
\centering
\resizebox{0.80\textwidth}{!}{%
\begin{minipage}{\textwidth}
\centering
\subfloat[]{%
    \includegraphics[width=0.47\textwidth,trim=5 5 7 8,clip]
    {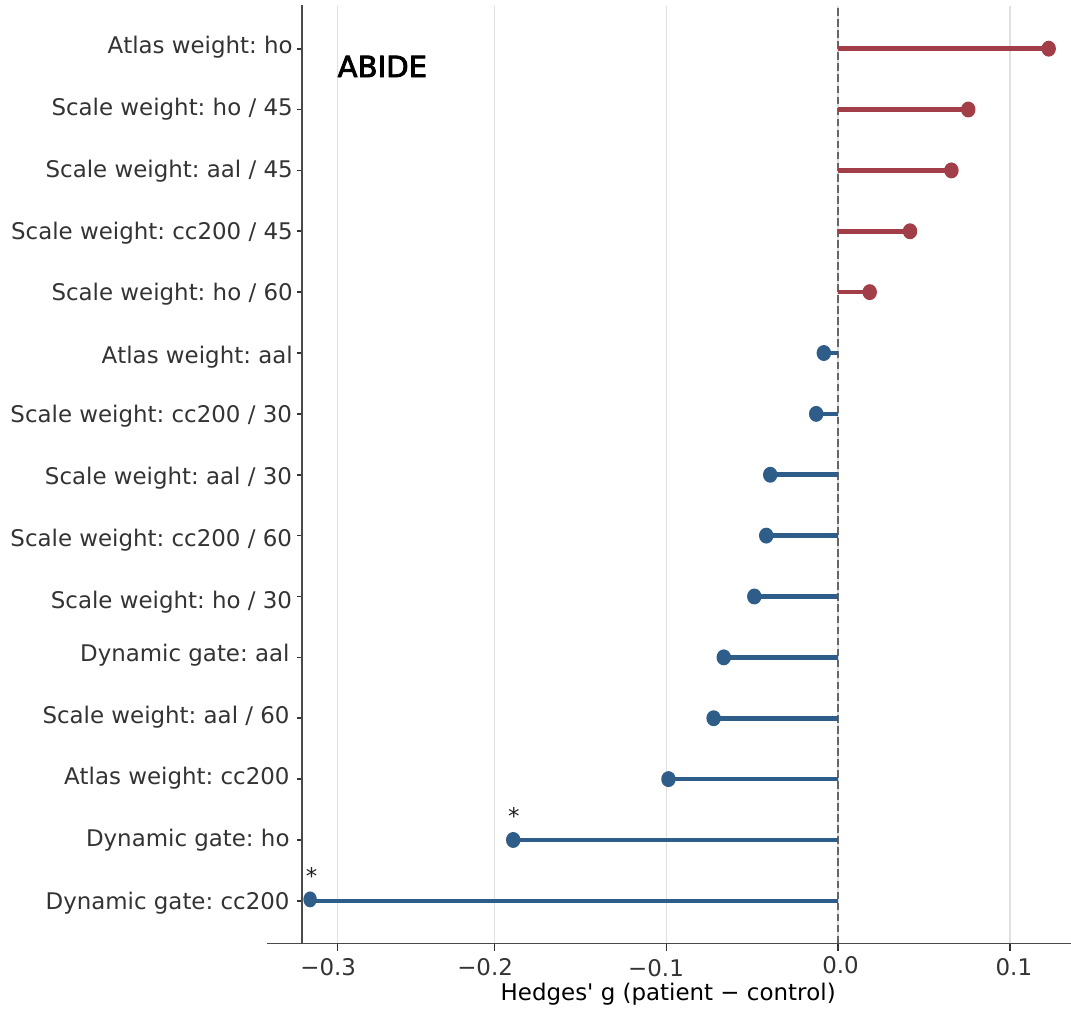}
}
\hfill
\subfloat[]{%
    \includegraphics[width=0.47\textwidth,trim=5 5 12 8,clip]
    {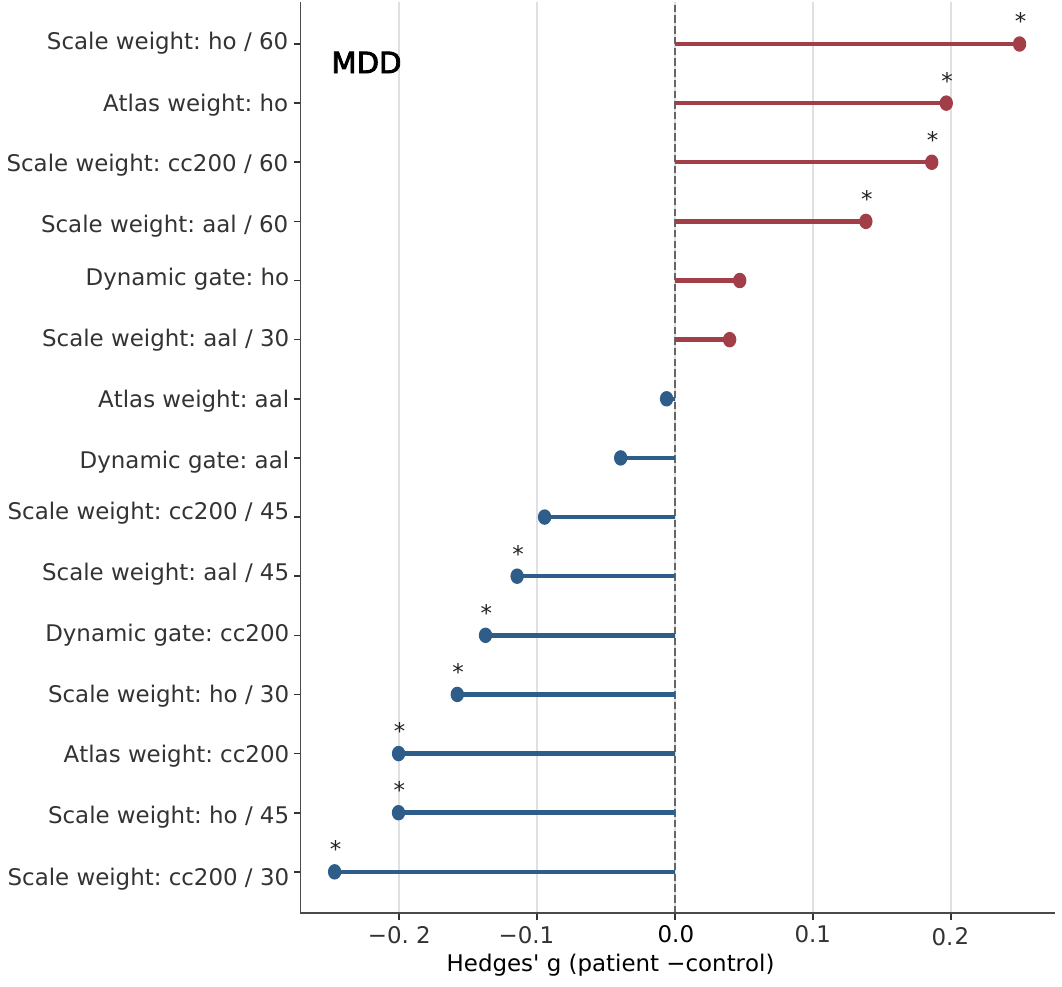}
}
\vspace{-3mm}
\subfloat[]{%
    \includegraphics[width=0.47\textwidth,trim=2 3 5 3,clip]
    {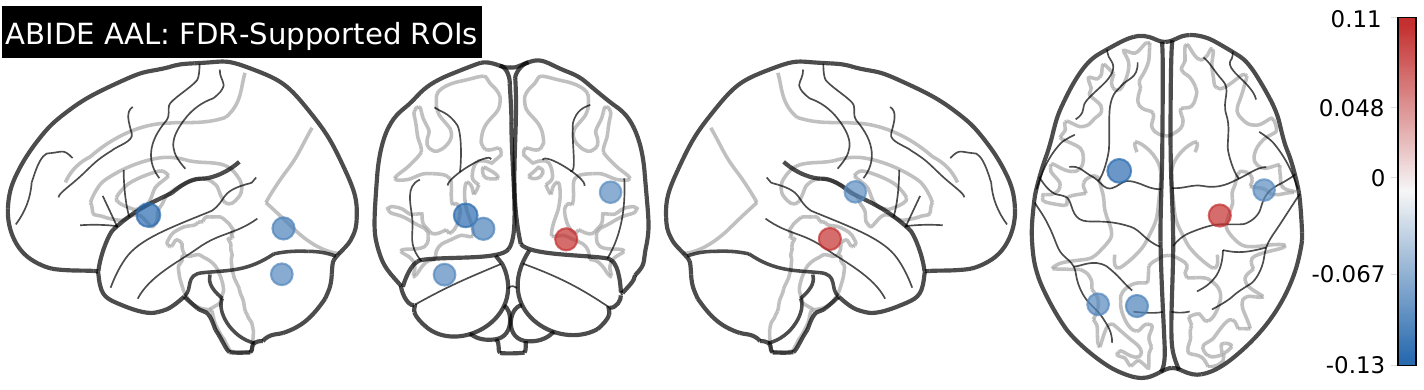}
}
\hfill
\subfloat[]{%
    \includegraphics[width=0.47\textwidth,trim=2 3 5 3,clip]
    {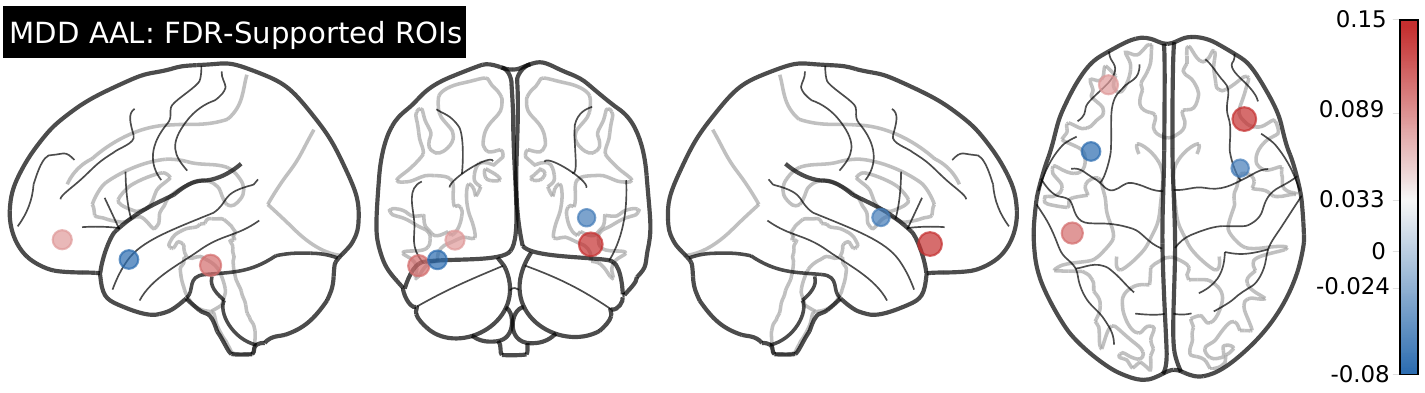}
}
\end{minipage}%
}
\vspace{-1mm}
\caption{Held-out RESDAR interpretability. (a)--(b) Patient--control
routing effects (Hedges' $g$). (c)--(d) FDR-supported ($q<0.05$)
nuisance-adjusted AAL attributions; red/blue denote positive/negative
coefficients.}
\label{fig:interpretability}
\vspace{-0.13in}
\end{figure*}

\section{Experiments and Results}

\vspace{-0.1in}
\subsection{Experimental Setup}
\vspace{-0.05in}

\textbf{Datasets and protocol.}
We evaluate RESDAR on the multisite ABIDE \textcolor{red}{(1,035 subjects; 530 ASD/505
controls)} and REST-meta-MDD (1,601; 830 MDD/771 controls) cohorts, with AAL,
Harvard--Oxford (HO), and CC200 representations.
All methods use identical five-fold subject-wise splits stratified by
site and diagnosis, with 20\% of each outer-training fold reserved for
validation. Fold-dependent transformations and SSL pretraining are
fitted on training subjects only. Performance is reported as
mean$\pm$SD over five test folds using ACC, SEN, SPE, and AUC.

\noindent\textbf{Comparisons and ablations.}
Baselines include static--dynamic FC with Elastic-Net logistic
regression and five multi-atlas models: MAF-GNN, AIDFusion, Spectral
Multi-Atlas GNN, METAFormer, and MADE-for-ASD
\cite{chen2026mafgnn,xu2025aidfusion,lee2024spectral,
mahler2023metaformer,liu2024made}. Ablations remove dynamic FC,
entropy regularization, masked-scale pretraining, or adaptive routing.

\subsection{Classification and Ablation Results}
\vspace{-0.05in}
\textbf{Classification.}
Table~\ref{tab:main_results} reveals a dataset-dependent role of
dynamic connectivity. On ABIDE, Dynamic FC + Elastic-Net improves over
its static counterpart and attains the highest AUC (78.35\%), confirming
that time-varying connectivity carries useful discriminative information.
RESDAR, however, provides the most balanced performance, achieving the
highest ACC (72.08\%) and SPE (73.58\%), while remaining within 0.79
and 0.91 points of the best SEN and AUC, respectively.
It also outperforms all deep multi-atlas models in ACC
and AUC. In contrast, on REST-meta-MDD, static Elastic-Net outperforms its
dynamic counterpart in ACC and AUC, indicating that the benefit of
dynamic FC is not uniform across cohorts. RESDAR leads all reported metrics on this
dataset, reaching 69.52\% ACC and 75.35\% AUC. 
These findings support learning the static--dynamic contribution rather than imposing a fixed preference.

\noindent\textbf{Ablation and hyperparameter settings.}
Table~\ref{tab:ablation} assesses the contribution of the principal
RESDAR components. On ABIDE, static-only achieves
68.89\% ACC and 75.83\% AUC, whereas full RESDAR reaches the best
ACC (72.08\%), SEN (70.50\%), and AUC (77.44\%), corresponding to
gains of 3.19 and 1.61 percentage points in ACC and AUC, respectively.
Removing masked-scale pretraining, adaptive routing, or entropy
regularization reduces overall performance relative to the complete
model. On REST-meta-MDD, full RESDAR likewise provides the strongest
overall profile, reaching 69.52\% ACC, 72.17\% SEN, and 75.35\% AUC.
Although removing adaptive routing preserves the same ACC, it reduces
both SEN and AUC. Overall, the ablations support complementary
contributions from multiscale pretraining, adaptive static--dynamic
routing, and entropy regularization.
\textit{Settings:} Static/dynamic PCA caps are 320/64. Training uses AdamW (lr $=3\times10^{-4}$, batch 32) with weight decay
$2\times10^{-3}/10^{-2}$ for ABIDE/REST-meta-MDD. SSL uses 40 epochs,
feature/token masks 0.25/0.15, $(\lambda_{\rm mask},\lambda_{\rm sc})=(1,0.25)$, and a 3-epoch encoder freeze. Entropy regularization uses
$\lambda_H=0.02$ with 5-epoch warm-up and 10-epoch ramp.

\vspace{-2mm}
\subsection{Interpretability Analysis}
\vspace{-0.05in}


Fig.~\ref{fig:interpretability} reveals cohort-specific routing.
ASD shows lower HO/CC200 dynamic gates with increased HO and 45-TR weights, whereas REST-meta-MDD favors 60-TR scales, higher HO, and lower CC200 weighting. Thus, RESDAR does not collapse to a fixed branch, atlas, or scale. FDR-supported ($q<0.05$) AAL attributions involve putamen, lingual, hippocampal, cerebellar, and
opercular regions in ABIDE and orbitofrontal, temporal, and insular regions in REST-meta-MDD, consistent with prior ASD \cite{wang2021asd_dmn,wang2018asd_rest} and MDD
\cite{wang2017mdd_multimodal,sun2024mdd_dynamic} findings. These are discriminative model attributions, not causal biomarkers.


\vspace{-0.1in}
\section{Conclusion}
\vspace{-0.05in}
This study proposes RESDAR for adaptive routing between static and multiscale dynamic Riemannian connectivity across atlases. Subject- and atlas-specific routing adapts the static--dynamic contribution before multi-atlas fusion. Experiments on ABIDE and REST-meta-MDD show strong performance supported by ablation and interpretability analyses. Future work will validate RESDAR on independent cohorts.
{\normalsize
\bibliographystyle{IEEEbib}
\small \bibliography{refs}
}

\end{document}